\documentclass[12pt]{article}

\usepackage[left=1.0in,right=1.0in,top=1.0in,bottom=1.0in]{geometry}
\usepackage[version=3]{mhchem}
\usepackage[authoryear]{natbib}
\usepackage{fancyhdr}
\usepackage{xurl}
\usepackage{graphicx}
\usepackage{authblk}
\usepackage{threeparttable}
\usepackage[colorlinks=true,urlcolor=black,citecolor=black,linkcolor=black]{hyperref}
\usepackage{array}

\title{\bf{Simulation-based uncertainty quantification implementation for the Orbiting Carbon Observatory-2/3 missions}}

\author[1]{Jonathan Hobbs}
\author[1]{Amy Braverman}
\author[2]{Joaquim Teixeira}
\author[1]{Otto Lamminp\"{a}\"{a}}
\author[3]{Matthew Shen}

\affil[1]{Jet Propulsion Laboratory, California Institute of Technology}
\affil[2]{University of California, Los Angeles}
\affil[3]{Columbia University}

\date{November 30, 2026}

\makeatletter
\let\insertdate\@date
\makeatother

\begin{document}

\maketitle

\setlength{\headheight}{14pt}

\begin{abstract}
    The expanding role of remote sensing products in Earth system data records (ESDRs) is providing enhanced utility for science and applications through improved spatio-temporal coverage and resolution. A remote sensing retrieval algorithm produces estimates of geophysical quantities of interest (QOIs) from observed radiances. This inverse problem is subject to multiple sources of uncertainty. Simulation-based uncertainty quantification (SBUQ) is a framework for characterizing the end-to-end propagation of uncertainty through this complex observing and inference system. This work documents the implementation of SBUQ for retrievals of atmospheric carbon dioxide (CO$_2$) from the Orbiting Carbon Observatory-2 and -3 (OCO-2/3) satellites. The joint probabilistic behavior of the retrievals and true states is investigated through Monte Carlo experiments that incorporate realistic variation in atmospheric and surface conditions, along with plausible sources of error due to imperfect knowledge of the observing system. The procedure yields a statistical model for XCO$_2$, the column average \ce{CO2} concentration, given the retrieved state, and this model can be applied to operational data products.

    
\end{abstract}

\let\thefootnote\relax\footnotetext{\copyright 2026. All rights reserved.}

\clearpage

\section{Introduction}
 \label{sec:introduction} 

This document outlines the technical basis, specifications, and implementation for simulation based-uncertainty quantification (SBUQ) for the Orbiting Carbon Observatory-2/3 (OCO-2/3) missions. The development of the SBUQ methodology has been detailed by \citet{bravermanuq} and \citet{juqco2}, with an emphasis on implications for the remote sensing {\it{retrieval}}, an inverse problem involving inference for geophysical quantities of interest (QOIs) given observed satellite spectra. Acronyms used throughout the document are summarized in Table~\ref{tab:acronyms}.

\begin{table}[ht]
  \caption{List of acronyms.}
  \label{tab:acronyms}
  \begin{tabular}{ll}
    \hline
    \textbf{Acronym} & \textbf{Definition} \\
    \hline
   ABSCO & Absorption Coefficient \\
   ACOS & 
   Atmospheric Carbon Observations from Space \\
   AOD &
   Aerosol Optical Depth \\
   DWS & 
   Dust, Cloud Water, and Sea Salt Aerosol \\
   EOF &
   Empirical Orthogonal Function \\
   ESDR & 
   Earth System Data Record \\
   GEOS-IT &
   Goddard Earth Observing System for Instrument Teams \\
   GMM & 
   Gaussian Mixture Model \\
   IQR & Interquartile Range \\
   L2FP & 
   Level 2 Full Physics \\
   OCO-2/3 &
   Orbiting Carbon Observatory-2/3 \\
   PCA & 
   Principal Component Analysis \\
   QOI & Quantity of Interest \\
   QTS & Quick Test Set \\
   SAM & Snapshot Area Map \\
   SBUQ & Simulation-based Uncertainty Quantification \\
   SIF & Solar-induced Flourescence \\
   SOM & Self-organizing Map 
  \end{tabular}
\end{table}

\begin{figure}
    \centering
    \includegraphics[width=.92\textwidth]{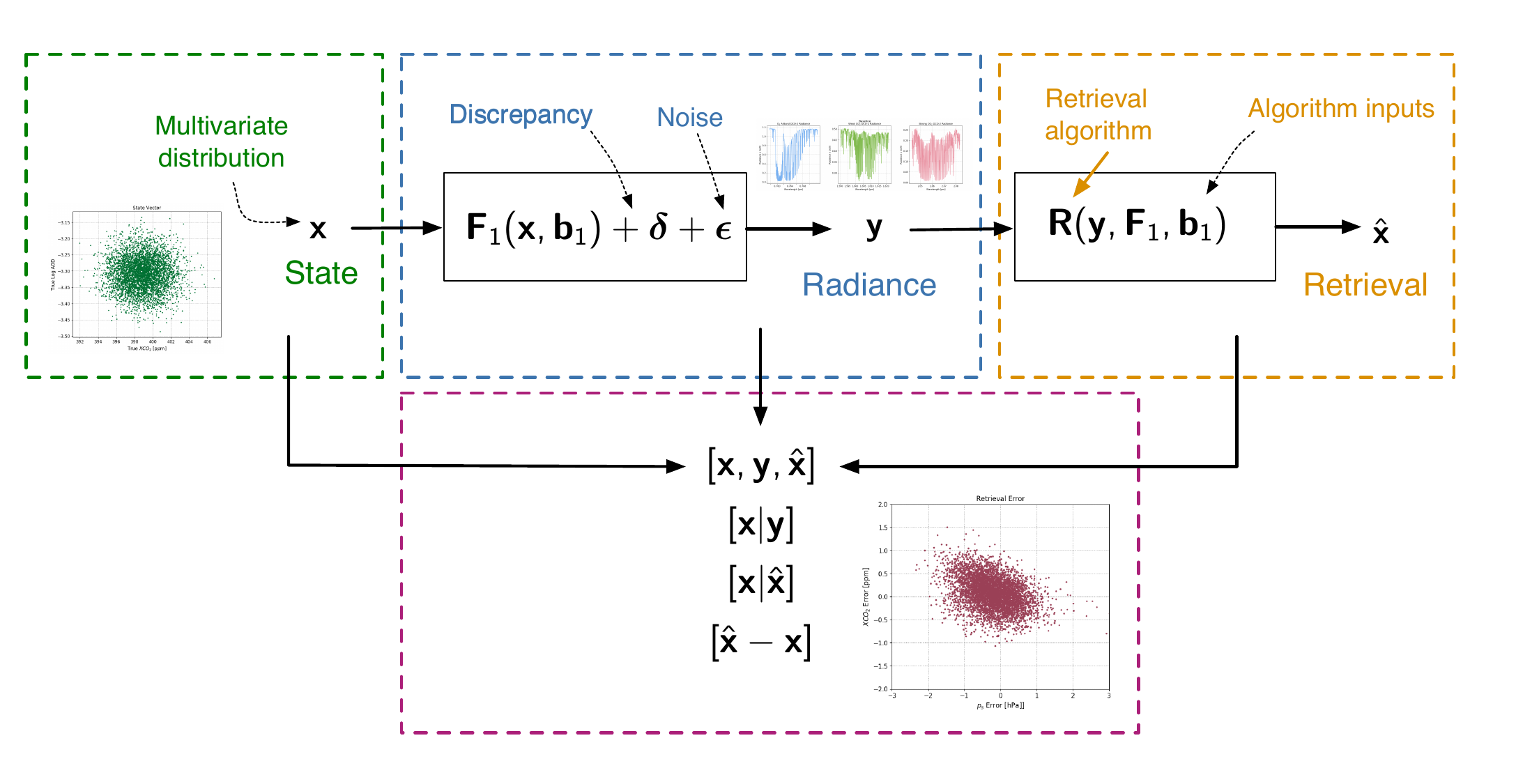} 
    \caption{Simulation-based uncertainty quantification framework for a remote sensing retrieval. Synthetic atmospheric state vectors are fed through a suitable forward model, followed by an operational retrieval algorithm.}
    \label{fig:sim_expt_schematic}
\end{figure}

The SBUQ framework is summarized schematically in Figure \ref{fig:sim_expt_schematic}; it is designed to provide a probabilistic representation of the OCO-2/3 observing system. The framework also prescribes a pipeline for executing a Monte Carlo simulation experiment for the observing system. In the simulation experiment, an ensemble of geophysical states is generated from a probability distribution. For OCO-2/3, the state vector, $\mathbf{x}$, contains approximately 50 elements and includes atmospheric \ce{CO2}, surface pressure, water vapor and temperature adjustment factors, aerosol properties, surface albedo, and instrument parameters. 

The ensemble of states is fed into a physical forward model $\mathbf{F}$; this model encodes known relationships (e.g. transmission, absorption, scattering) between the sun, surface, atmosphere, and the top-of-atmosphere radiation as a function of wavelength for the spectral ranges of the OCO-2/3 instruments. Since the forward model is imperfect, the simulation experiment includes the addition of random nonzero mean {\it{model discrepancy}}, $\boldsymbol{\delta}$, and random measurement noise, $\boldsymbol{\epsilon}$. The resulting {\it{radiances}}, $\mathbf{y}$, are intended to be representative of actual OCO-2/3 observations under similar conditions. In remote sensing, a single observation $\mathbf{y}$ and its associated geolocation information is often termed a {\it{sounding}}.

The simulation experiment then proceeds by carrying out the operational retrieval algorithm, which is the statistical/computational procedure for implementing the inverse problem of estimating the state given the observed radiances. The resulting estimated state vector $\hat{\mathbf{x}}$ is produced for each of the simulated radiance vectors. 

The state vector for OCO-2/3 includes atmospheric, surface, and instrument states and is detailed further in Section~\ref{sec:marginal} and in \citet{taylor_v11}. The state vector includes CO$_2$ concentrations at 20 vertical levels, represented as a subvector $\mathbf{x}_{\alpha}$. 
For OCO-2/3, a primary QOI is the scalar-valued column average dry air mole fraction of \ce{CO2}, termed \ce{XCO2}. This QOI is a weighted average of the vertical profile,
\[ \textrm{XCO}_2 = \mathbf{h}^{T} \mathbf{x}_{\alpha} . \] 
The pressure-weighting vector $\mathbf{h}$ is known and exhibits minor variation across soundings.

The corresponding retrieved version is defined analogously,
\[ \widehat{\textrm{XCO}}_{2}^{\textrm{raw}} = \mathbf{h}^{T} \hat{\mathbf{x}}_{\alpha}^{\textrm{raw}}, \] 
where these estimated quantities are the raw retrieved states from the OCO-2/3 Level 2 Full Physics (L2FP) retrieval. The OCO-2/3 processing pipeline also includes a bias-correction procedure that yields a corrected estimate \citep{v11dug},
\[ \widehat{\textrm{XCO}}_{2}^{\textrm{bc}} = \hat{g} \left ( \hat{\mathbf{x}}^{\textrm{raw}},  \widehat{\textrm{XCO}}_{2}^{\textrm{raw}} \right ) . \]
The bias-corrected XCO$_2$ is a widely used science data product from the OCO missions \citep{taylor_v11}. As Figure~\ref{fig:sim_expt_schematic} indicates, the SBUQ pipeline provides a probabilistic framework for the relationship between the true XCO$_2$ and the retrieved state.


This document includes additional details on the implementation of SBUQ for OCO-2/3. This strategy was implemented for the missions' instruments, along with the forward models and retrieval algorithms defined in 
the most recent two versions of the Atmospheric Carbon Observations from Space (ACOS) retrieval algorithm \citep{ocoatbd_v10}. ACOS Version 10 (V10) and the corresponding data products are described in \citet{taylor_v10} and \citet{v10dug}, and the Version 11 (V11) algorithm and products are described in \citet{taylor_v11} and \citet{v11dug}.

The SBUQ pipeline incorporates information from multiple OCO-2/3 science data products, which are summarized in Table~\ref{table:ocoproducts}. 
Each of the key steps in the SBUQ pipeline is described in a subsequent section: 
\begin{itemize}
    \item Section \ref{sec:templates}: Templates and Reference Soundings
    \item Section \ref{sec:marginal}: Ensemble (Marginal) Distributions
    \item Section \ref{sec:discrepancy}: Model Discrepancy
    \item Section \ref{sec:simretrieve}: Retrieval Simulations
\end{itemize}


\begin{table}[!ht]
\caption{OCO-2/3 science data products used in simulation-based uncertainty quantification experiment pipeline.}
\label{table:ocoproducts}
\vspace*{0.15in}
\begin{tabular}{l l l||l} 
\hline
 \textbf{Short Name} & 
 \textbf{Ver.} & \textbf{DOI} & \textbf{SBUQ Use}   \\ \hline
OCO2\_L1B\_Science & 11r & \href{https://doi.org/10.5067/H93644NLXWX9}{10.5067/H93644NLXWX9} & Ref. sounding metadata,  \\
 & 11.2r & \href{https://doi.org/10.5067/V9I3J4EGQG7N}{10.5067/V9I3J4EGQG7N} & Instrument parameters $\mathbf{b}$  \\
OCO3\_L1B\_Science & 11r & \href{https://doi.org/10.5067/RMPCRNS60ICX}{10.5067/RMPCRNS60ICX} &  \\
\hline
OCO2\_L2\_Met  & 11.2r & \href{https://doi.org/10.5067/JFLOW2CC07NG}{10.5067/JFLOW2CC07NG} & Ref. sounding metadata, \\
OCO3\_L2\_Met & 11r & \href{https://doi.org/10.5067/X8YNB7CQAK3R}{10.5067/X8YNB7CQAK3R} & Aerosol types,  \\
 & &  & Atmospheric parameters $\mathbf{b}$ \\
\hline
OCO2\_L2\_Diagnostic & 11r & \href{https://doi.org/10.5067/W7VKFGL4W1QA}{10.5067/W7VKFGL4W1QA}  & State vector ensembles $\mathbf{x}_{\textrm{ens}},$ \\
 & 11.2r & \href{https://doi.org/10.5067/3LTYEL5PPMWB}{10.5067/3LTYEL5PPMWB}  & A priori states $\mathbf{x}_a$, \\
OCO3\_L2\_Diagnostic & 11r & \href{https://doi.org/10.5067/BJG9MSMOKJS9}{10.5067/BJG9MSMOKJS9}  & Measurement noise $\boldsymbol{\Sigma}_{\epsilon}$ \\ \hline
OCO2\_L2\_Lite\_FP & 11.2r & \href{https://doi.org/10.5067/70K2B2W8MNGY}{10.5067/70K2B2W8MNGY}  & Bias-corrected  $\widehat{\textrm{XCO}}_2^{\textrm{bc}}$, \\
OCO3\_L2\_Lite\_FP & 11r & \href{https://doi.org/10.5067/8U0VGVQC7HZG}{10.5067/8U0VGVQC7HZG}  & State vector ensembles $\mathbf{x}_{\textrm{ens}}$, \\  
& &  & Retrieval quality information  \\ \hline
OCO2\_L2\_Lite\_SIF & 11r & \href{https://doi.org/10.5067/OTRE7KQS8AU8}{10.5067/OTRE7KQS8AU8}  & Bias-corrected SIF \\
 & 11.2r & \href{https://doi.org/10.5067/8XXUQU7HBGBL}{10.5067/8XXUQU7HBGBL}  & State vector ensembles $\mathbf{x}_{\textrm{ens}}$, \\
OCO3\_L2\_Lite\_SIF & 11r & \href{https://doi.org/10.5067/HC776J71KV41}{10.5067/HC776J71KV41} & Retrieval quality information \\ \hline
\nocite{oco2_l1bsci_v11,oco2_l1bsci_v11_2,oco3_l1bsci_v11}
\nocite{oco2_l2dia_v11,oco2_l2dia_v11_2,oco3_l2dia_v11}
\nocite{oco2_l2met_v11_2,oco3_l2met_v11}
\nocite{oco2_lite_v11,oco3_lite_v11}
\nocite{oco2_ltsif_v11,oco2_ltsif_v11_2,oco3_ltsif_v11}
\end{tabular}
\end{table}

\section{Geophysical Templates}
\label{sec:templates}

\begin{figure}
    \centering
    \includegraphics[width=.96\textwidth]{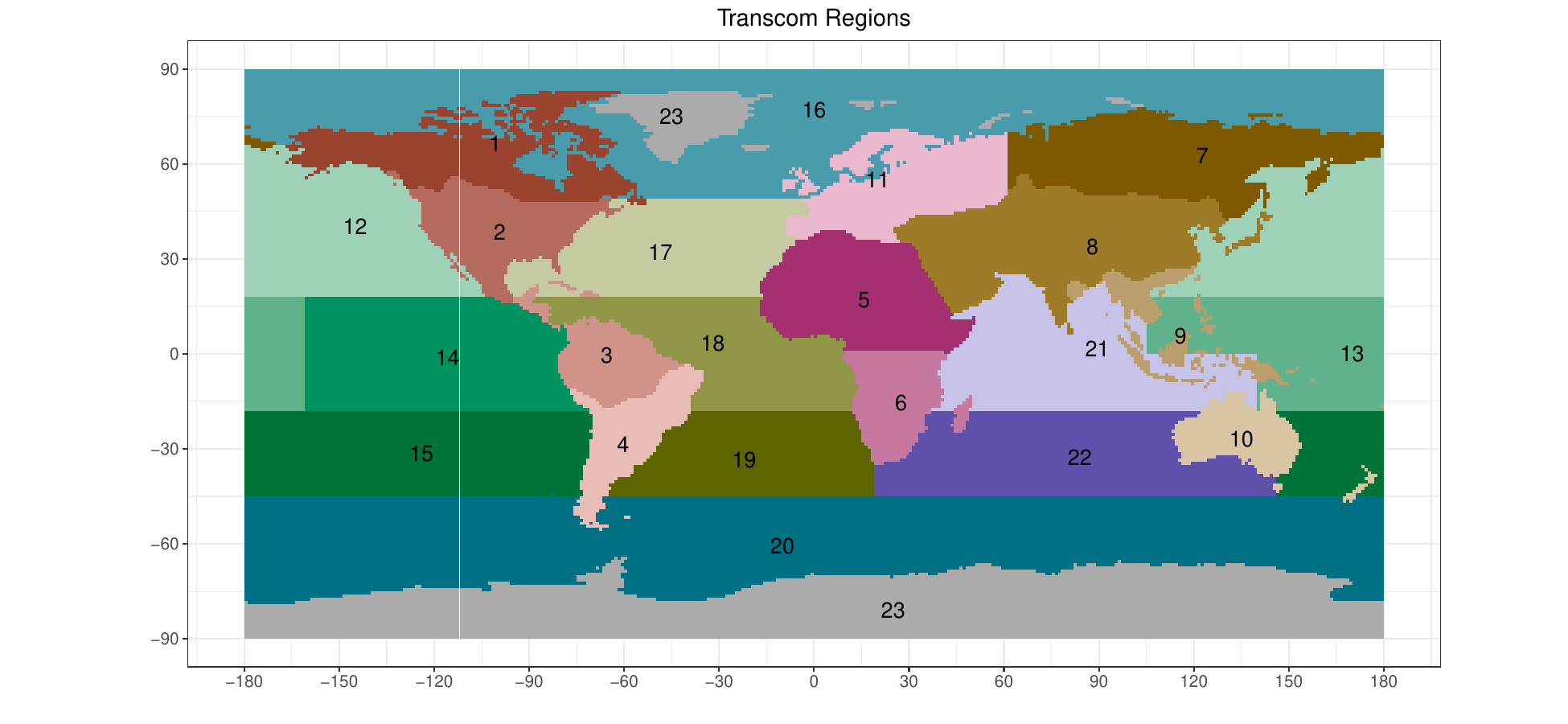} 
    \caption{Global map of Transcom regions. The ocean Transcom regions (12-22) are used as geophysical templates for OCO-2/3 ocean simulation experiments.}
    \label{fig:transcom}
\end{figure}

Since long-term and seasonal trends are present in atmospheric \ce{CO2}, and observing conditions for OCO-2/3 evolve seasonally, the simulation experiments are executed separately for each month in the data record. Within a single month's experiment, stratification/blocking and replication are also invoked to generate a realistic ensemble for widespread use. First, a coarse stratification is performed to develop a small set of {\it{geophysical templates}}. In \citet{bravermanuq}, this stratification was geographic, with templates corresponding to Transcom regions \citep{gurney_transcom_2003} used extensively in carbon cycle science. The regions are shown in Figure~\ref{fig:transcom}. 

For the simulation experiments, each template/cluster has a unique distribution for the state $\mathbf{x}$ and for the model discrepancy $\boldsymbol{\delta}$. The Transcom region stratification resulted in substantial heterogeneity in state vectors over land templates, so the approach has been refined for ACOS V10/V11 data products. As discussed in the next subsection, the current SBUQ implementation  has invoked templates based on clustering of OCO-2/3 land observations, but the Transcom regions are retained as templates for ocean observations.

\subsection{Stratification via Clustering}

Stratification using self-organizing maps (SOMs) produces subpopulations of OCO-2/3 observations that are relatively homogeneous versus the global collection. Over land, the SOM-based clustering yields smaller within-cluster variability in the key state variables versus the regional approach with a similar number of subpopulations. SOM clustering is performed using retrieved quantities for all OCO-2/3 land observations with successfully converged L2FP retrievals.

\begin{figure}
    \centering
    \includegraphics[width=.96\textwidth]{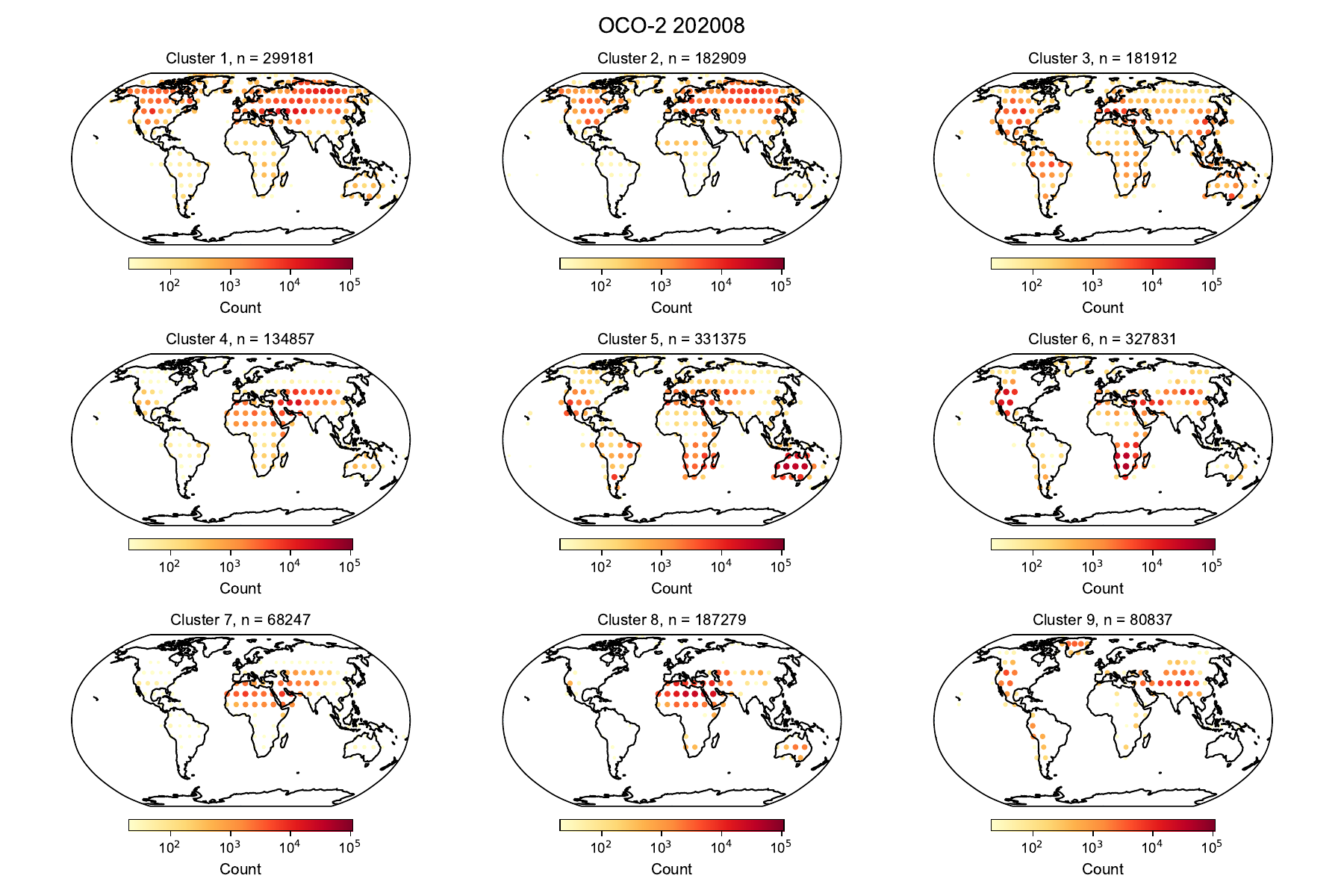} 
    \caption{Self-organizing map (SOM) clustering results for OCO-2 land data for August 2020. Colors represent the number of soundings per cluster in $5^{\circ} \times 5^{\circ}$ bins.}
    \label{fig:oco2_clustmap}
\end{figure}

\begin{figure}
    \centering
    \includegraphics[width=.96\textwidth]{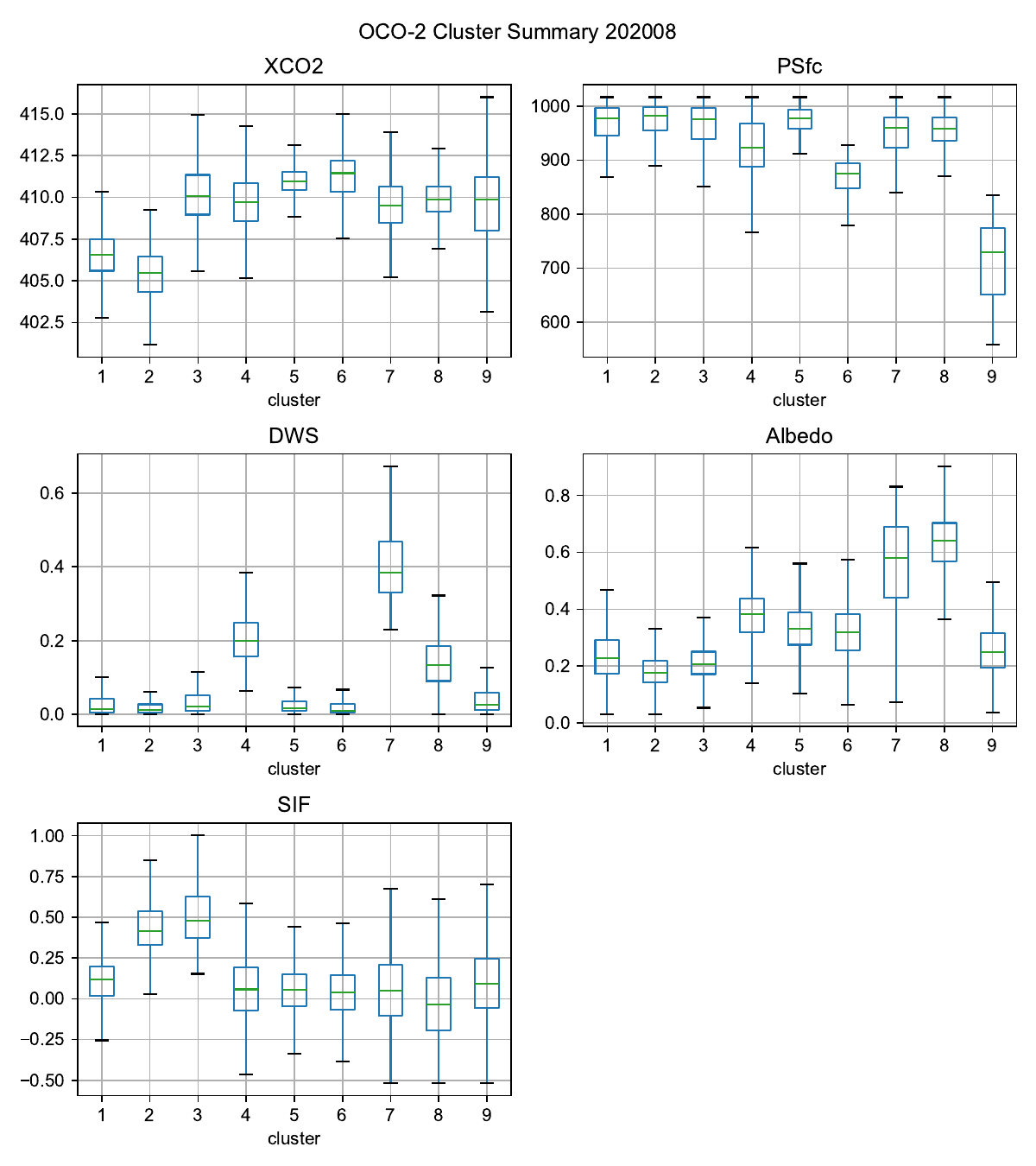} 
    \caption{Distribution of selected variables by SOM cluster for OCO-2 land data for August 2020. The variables included in clustering are XCO$_2$, surface pressure (PSfc), total large particle aerosol optical depth (DWS), weak CO$_2$ band albedo, and solar-induced fluorescence (SIF). Outliers have been removed from the boxplots.}
    \label{fig:oco2_clustdist}
\end{figure}

Variables used in the SOM clustering are the bias-corrected XCO$_2$, bias-corrected solar-induced fluorescence (SIF), surface pressure, total aerosol optical depth (AOD), and weak CO$_2$ band surface reflectance (albedo). Each variable is centered and scaled using its global mean and standard deviation prior to clustering. To maintain a similar number of subpopulations to the original Transcom approach, nine-cluster solutions are used for each month. Figure~\ref{fig:oco2_clustmap} displays maps with the number of OCO-2 observations in $5^{\circ} \times 5^{\circ}$ bins for each of the nine clusters in August 2020. Some clusters are highly concentrated geographically while others include a large number of observations on multiple continents. Figure~\ref{fig:oco2_clustdist} summarizes the distribution of the clustering variables for the same month.

%

\subsection{Reference Soundings}

Within each template/cluster, further stratification is performed to ensure adequate representation of the range of OCO-2/3 observing conditions, encapsulated in forward-model parameters $\mathbf{b}$. These {\it{reference soundings}} are selected from the collections of OCO-2/3 observations assigned to each cluster, with the number of reference soundings $n_{\textrm{ref},i}$ proportional to $n_{\textrm{nens},i}$, the number of OCO-2/3 observations in cluster/template $i$. In order to span the range of key observing characteristics among reference soundings, a space-filling Latin hypercube procedure is used \citep{gramacy}. The control variables used for the sampling are the solar zenith angle, cross-track footprint index, and prior AOD. 

\begin{figure}
    \centering
    \includegraphics[width=.8\textwidth]{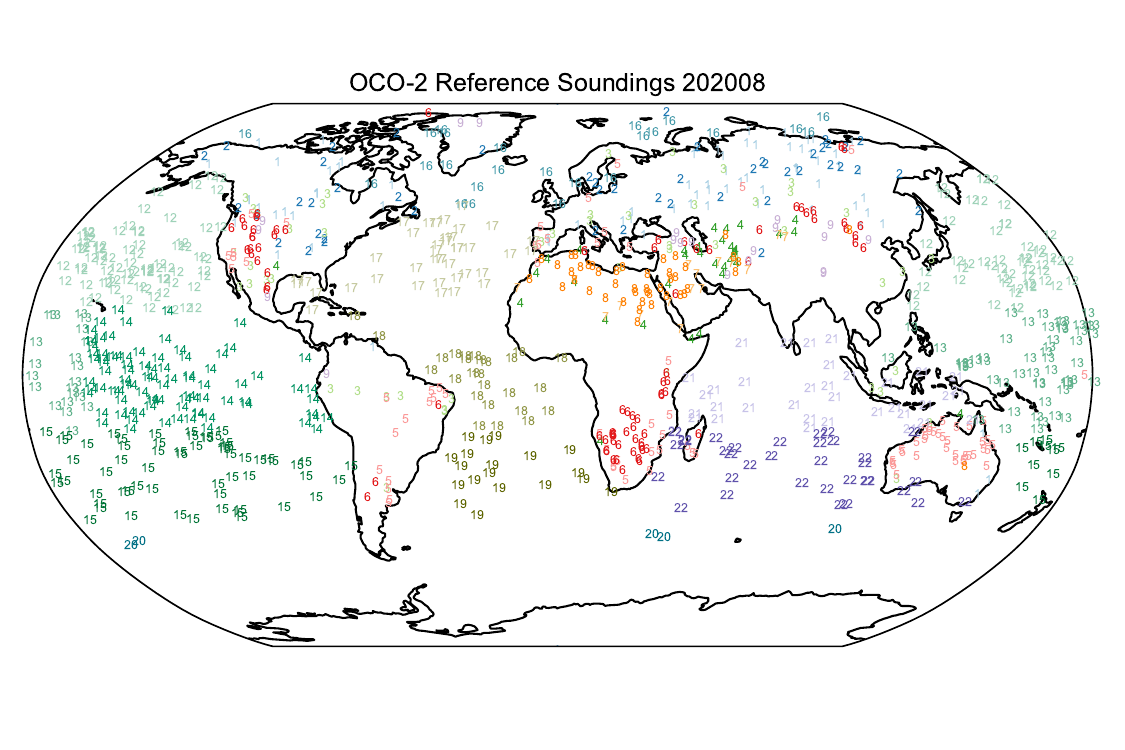} 
    \caption{Locations of reference soundings for OCO-2 simulation experiments during August 2020. Colors and labels indicate the geophysical template (SOM clusters over land, Transcom regions over ocean) for each sounding.}
    \label{fig:oco2_refsdg}
\end{figure}

\begin{figure}
    \centering
    \includegraphics[width=.8\textwidth]{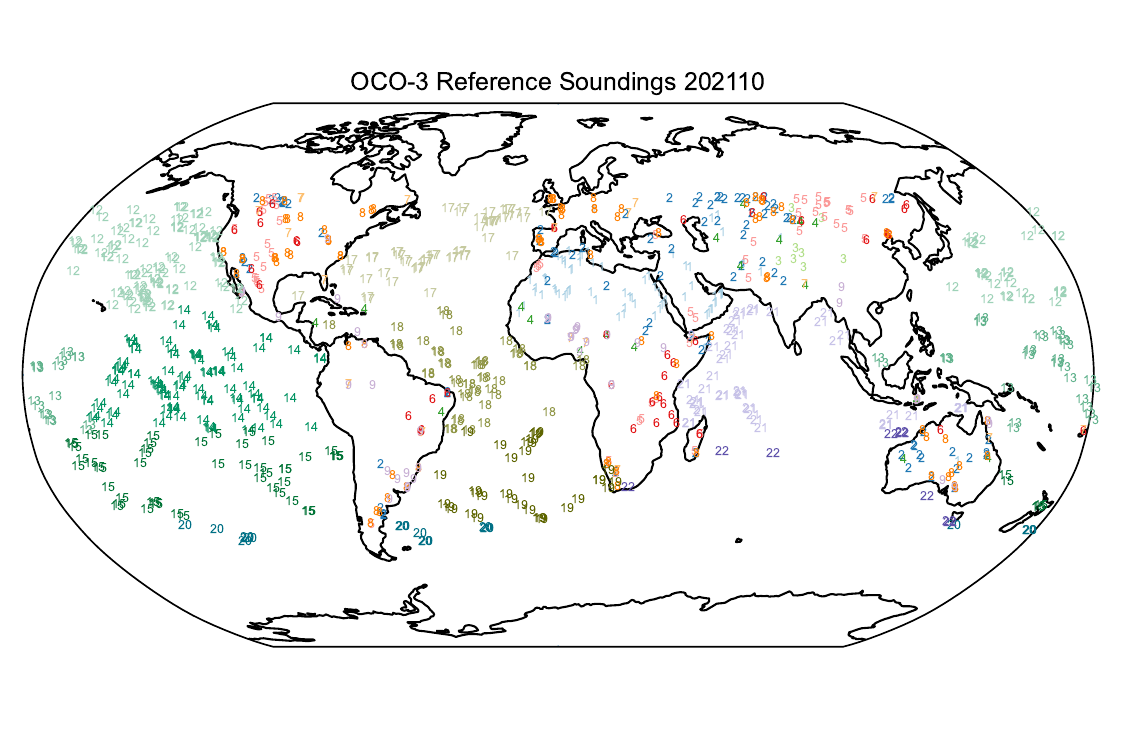} 
    \caption{Locations of reference soundings for OCO-3 simulation experiments during October 2021. Colors and labels indicate the geophysical template (SOM clusters over land, Transcom regions over ocean) for each sounding.}
    \label{fig:oco3_refsdg}
\end{figure}

For each land and ocean template, two collections of reference soundings are sampled. First, a large collection of $n_{\textrm{ref},i} \approx 500$ soundings is selected for forward model evaluations used in estimating model discrepancy, described in Section~\ref{sec:discrepancy}. In addition, a smaller collection of $n_{\textrm{ref},i} \approx 50$ soundings is selected for the SBUQ retrieval simulations, described in Section~\ref{sec:simretrieve}. Examples of this latter collection for August 2020 are shown for OCO-2 in Figure~\ref{fig:oco2_refsdg}. Figure~\ref{fig:oco3_refsdg} depicts the OCO-3 reference soundings for October 2021. The selection of reference soundings aims to span the range of observing conditions in a similar fashion to the quick test sets (QTS) assembled for operational quality filtering and bias correction \citep{v11dug}.

\section{Marginal Distributions}
\label{sec:marginal}


The SBUQ pipeline shown in Figure~\ref{fig:sim_expt_schematic} begins with a specification of the {\it{marginal distribution}} for the state vector $\mathbf{x}$. In the remote sensing literature, this is sometimes described as the {\it{ensemble distribution}} \citep{rodgers}. The ACOS algorithm encodes known large-scale spatial and temporal variability in CO$_2$ and other state variables in the prior state $\mathbf{x}_a$. For the SBUQ pipeline, marginal distributions, $[\mathbf{x} - \mathbf{x}_a]$, are assembled for the deviation of the state from the a priori. As outlined in \citet{bravermanuq}, these distributions are Gaussian mixture models (GMMs) with parameters estimated from an ensemble of states, $\mathbf{x}_{\textrm{ens},i,j}; j = 1, \ldots, n_{\textrm{ens},i}$, for each geophysical template. 

The ensemble is assembled from $n_{\textrm{ens},i}$ retrieved OCO-2/3 state vectors in each template. The collection includes all successful L2FP retrievals for the month and template in question. Some retrievals with poor retrieval goodness-of-fit or extreme values for specific state vector elements are removed. Notably, this filtering is less stringent than the binary quality flags provided in the missions' Lite CO$_2$ data products \citep{v11dug}. The data for the ensemble states $\mathbf{x}_{\textrm{ens}}$ are assembled from the missions' Level 2 science data products, including the Diagnostic, Lite CO$_2$, and Lite SIF collections (Table~\ref{table:ocoproducts}). 

The raw retrieved states, denoted $\hat{\mathbf{x}}^{\textrm{raw}}$, serve as the basis for $\mathbf{x}_{\textrm{ens}}$. However, expert guidance and experience with the simulation framework have prompted substitutions of alternate quantities for some elements of $\mathbf{x}_{\textrm{ens}}$. The implementations for land and ocean states are summarized in Table~\ref{table:stateens}. For example, the prior surface pressure is obtained from the Goddard Earth Observing System for Instrument Teams (GEOS-IT) meteorological analysis and is regarded as highly accurate, so this is used in $\mathbf{x}_{\textrm{ens}}$ in place of the retrieved surface pressure.

\begin{table}[!ht]
\caption{State vector elements and their treatment for an ensemble state $\mathbf{x}_\textrm{ens}$ in constructing template ensembles and assessing model discrepancy for OCO-2/3 retrievals. }
\label{table:stateens}
\vspace*{0.15in}
\begin{threeparttable}
\begin{tabular}{ m{0.30\linewidth}  m{0.12\linewidth}  m{0.2\linewidth}  m{0.2\linewidth} } 
\hline
 \textbf{State Vector Group}  & \textbf{Size} & \textbf{Land} & \textbf{Ocean}  \\
\hline
 CO$_2$ Profile & 20 & Bias correction &  Bias correction \\
 Temperature & 1 & Retrieved & Retrieved \\
 Surface Pressure & 1 & Prior mean & Prior mean \\
 Water Vapor & 1 & Retrieved & Retrieved  \\
 MERRA Aerosol & 3 $\times$ 2 & Retrieved & Prior mean\tnote{b} \\
 Cloud Ice/Water & 3 $\times$ 2 & Retrieved & Prior mean\tnote{b}  \\
 Stratospheric Aerosol & 3 & Retrieved & Prior mean\tnote{b} \\
 BRDF\tnote{a} \; Surface Model & 3 $\times$ 3 & Retrieved & \\
 Wind Speed & 1 & & Retrieved \\
 Cox-Munk Scaling & 2 $\times$ 3 & & Prior mean \\
 Solar-induced Fluorescence & 2 & Retrieved & \\
 Spectral Dispersion & 2 $\times$ 3 & Retrieved & Retrieved \\
\hline
\end{tabular}

\begin{tablenotes}
\item[a] Bidirectional reflectance distribution function. \item[b] Weighted combination, $\kappa \; \mathbf{x}_a + (1-\kappa) \; \hat{\mathbf{x}}^{\textrm{raw}}$, is used. Tuned value of $\kappa=0.7$ has been selected.
\end{tablenotes}
\end{threeparttable}
\end{table}

The within-template distribution of bias-corrected XCO$_2$ \citep{v11dug}, as opposed to its raw retrieved counterpart, serves as a suitable representation of the column-average concentration for inclusion in $\mathbf{x}_{\textrm{ens}}$. However, the simulation framework also requires a reasonable depiction of the vertical profile that is consistent with the bias-corrected column value. An adjustment to the vertical profile is made using linear contrasts and conditional simulation. The standard representation of the CO$_2$ concentration vector $\mathbf{x}_{\alpha}$ simply concatenates the 20 level-specific concentrations, 

\[  \mathbf{x}_{\alpha} \equiv \left [ \begin{array}{c c c c} x_1 & x_2 & \ldots & x_{20}   \end{array} \right ]^T \]

The vector can be equivalently represented with a set of 20 linearly independent contrasts. For example, one element can be $\textrm{XCO}_2 = \mathbf{h}^{T} \mathbf{x}_{\alpha}$, and subsequent elements can be deviations for individual vertical levels. The corresponding vector of contrasts, $\mathbf{x}^{*}_{\alpha}$, becomes
  \begin{align} \mathbf{x}^{*}_{\alpha} & \equiv \left [ \begin{array}{c c c c} x^{*}_{0} &  x^{*}_{1} & \ldots & x^{*}_{19} \end{array}  \right ]^{T} \nonumber \\
    & = \left [ \begin{array}{c c c c} \mathbf{h}^{T} \mathbf{x}_{\alpha} &
                               x_1 - \mathbf{h}^{T} \mathbf{x}_{\alpha} & \ldots & x_{19} - \mathbf{h}^{T} \mathbf{x}_{\alpha} \end{array} \right ]^{T} \label{eq:contrast}
  \end{align}

A corresponding contrast vector can be computed for the a priori state vector. The ensemble of raw retrieved states $\hat{\mathbf{x}}^{\textrm{raw}}$ contains sufficient information to assemble a distribution for $\mathbf{x}_{\alpha}^{*}$, where the first element of the vector is $x_0^{*}= \widehat{\textrm{XCO}}_{2}^{\textrm{raw}}$. The mean and covariance of this distribution are estimated for each template. From this joint distribution, the conditional mean and covariance for $[\mathbf{x}^{*}_{1 \ldots 19} | x^{*}_0]$ is computed. Then, $x_0^{*}= \widehat{\textrm{XCO}}_{2}^{\textrm{raw}}$ is replaced with $x_0^{*}= \widehat{\textrm{XCO}}_{2}^{\textrm{bc}}$, and a sample from the above conditional distribution is drawn. The resulting CO$_2$ vertical profile, denoted $\hat{\mathbf{x}}^{\textrm{bc}}_{\alpha}$, is consistent with the bias-corrected XCO$_2$ and maintains variability and correlation across vertical levels. This vertical profile is used in the ensemble state $\mathbf{x}_{\textrm{ens}}$.

A GMM is fit to the collection of ensemble states' deviations from their a priori means,
$\mathbf{x}_{\textrm{ens},i,j} - \mathbf{x}_{a,i,j}; j = 1, \ldots, n_{\textrm{ens},i}$, for each geophysical template. A principal component analysis (PCA) on the ensemble is performed to reduce dimensionality, and rescaling from PCs to physical state units follows the procedure outlined in Section 3.2 of \citet{bravermanuq}. The resulting marginal distribution, 
\begin{equation}
   (\mathbf{x} - \mathbf{x}_a) \sim \textrm{GMM} \left (Q_i, \{\boldsymbol{\mu}_{\mathbf{x},i,q}, \boldsymbol{\Sigma}_{\mathbf{x},i,q}, \pi_{\mathbf{x},i,q} \}_{q=1}^{Q_i} \right ), \label{eq:marggmm} 
\end{equation}
is parametrized with $Q_i$ mixture components, each having a mean vector $\boldsymbol{\mu}_{\mathbf{x},i,q}$, covariance matrix $\boldsymbol{\Sigma}_{\mathbf{x},i,q}$, and mixture proportion $\pi_{\mathbf{x},i,q}$. These distributions are the generative models for simulating states in the SBUQ pipeline.

\begin{figure}
    \centering
    \includegraphics[width=.96\textwidth]{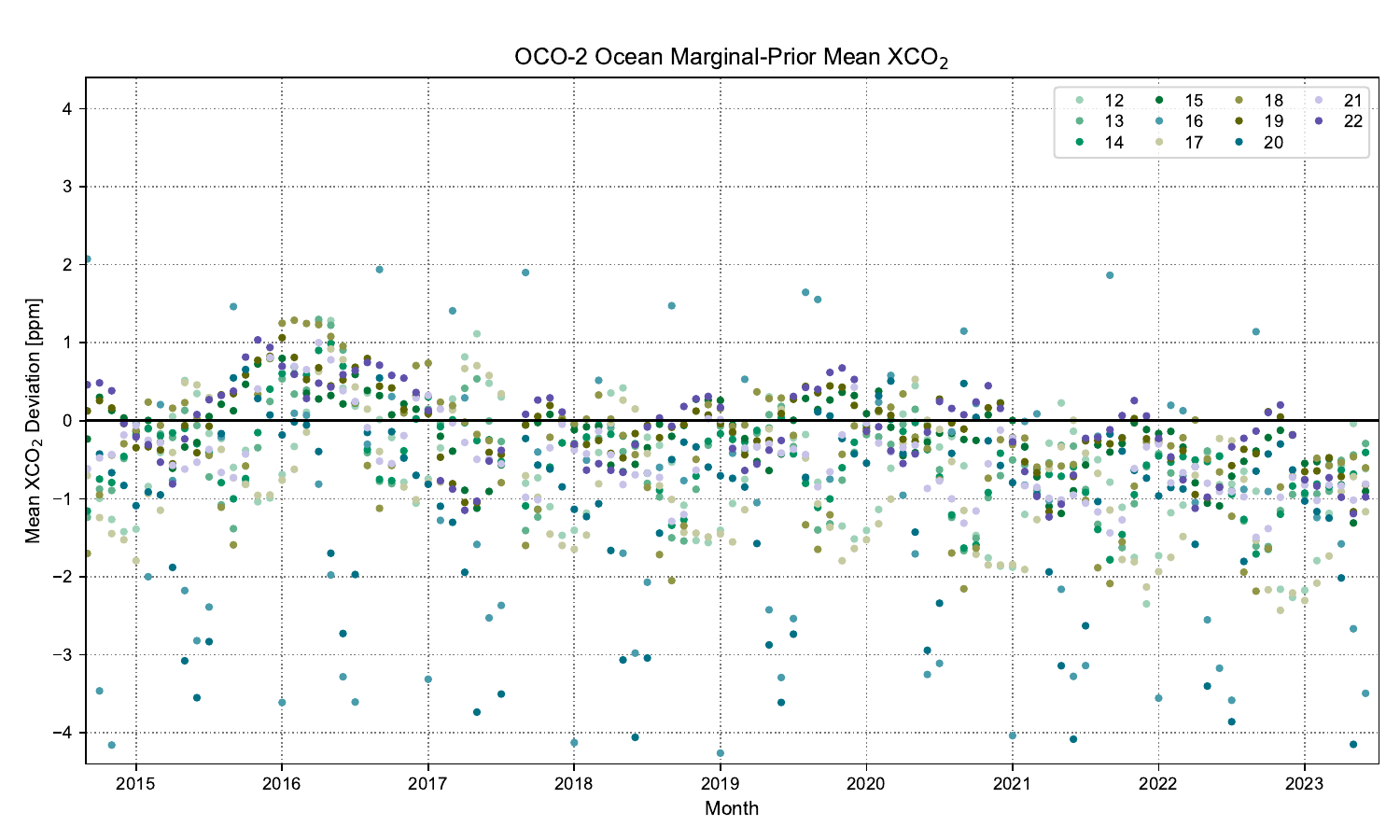} 
    \caption{Estimated marginal mean deviation from a priori XCO$_2$ for OCO-2 across ocean Transcom regions for each month between September 2014 and June 2023.}
    \label{fig:oco2_marg_xco2}
\end{figure}

Figure~\ref{fig:oco2_marg_xco2} shows the monthly time series of the estimated marginal mean XCO$_2$ deviation from the a priori for OCO-2 ocean templates across the first nine years of the mission (2014-23). The monthly cadence for the templates picks up on seasonal cycles and interannual variability in the atmospheric state. Notably, the variability in XCO$_2$ in these template marginal distributions is often on the order of a few ppm (not shown), which is smaller than the assumed a priori uncertainty in the operational ACOS algorithm \citep{ocoatbd_v10}. 

\section{Model Discrepancy}
\label{sec:discrepancy}

A key objective for the simulation experiments is to produce patterns of retrieval bias in XCO$_2$ that mimic those uncovered in the operational mission data products. A realistic representation of the model discrepancy $\boldsymbol{\delta}$ is needed to meet this objective.

The current estimation of model discrepancy is based on the definition from \citet{bravermanuq}, 

\begin{equation}
\boldsymbol{\delta} =  \mathbf{F}_0 (\mathbf{x},\mathbf{b}_0) - \mathbf{F}_1 (\mathbf{x},\mathbf{b}_1), 
    \label{eq:discrepdef}
\end{equation}
 where $\mathbf{F}_1, \mathbf{b}_1$ are the operational (working) forward model and parameters and $\mathbf{F}_0, \mathbf{b}_0$ are the true counterparts. The discrepancy is the difference in forward model evaluations at the {\it{true}} state $\mathbf{x}$. While the true state is unavailable in practice, there is potential to make use of available operational data to approximate the discrepancy after some rearrangement of (\ref{eq:discrepdef}). Following \citet{bravermanuq}, the {\it{modeled radiance}} $\hat{\mathbf{y}} = \mathbf{F}_1 ( \hat{\mathbf{x}}^{\textrm{raw}},\mathbf{b}_1 )$, which is the evaluation of the working forward model at the retrieved state, is added and subtracted in the discrepancy expression. 

  \begin{align}
    \boldsymbol{\delta} & =  \mathbf{F}_0 (\mathbf{x},\mathbf{b}_0) - \mathbf{F}_1 (\mathbf{x},\mathbf{b}_1) +
    \mathbf{F}_1 ( \hat{\mathbf{x}}^{\textrm{raw}},\mathbf{b}_1 ) - \mathbf{F}_1 ( \hat{\mathbf{x}}^{\textrm{raw}},\mathbf{b}_1 ) \nonumber \\
   & = \left [  \mathbf{F}_0 (\mathbf{x},\mathbf{b}_0) - \mathbf{F}_1 ( \hat{\mathbf{x}}^{\textrm{raw}},\mathbf{b}_1 ) \right ] \label{eq:delta0} \\ 
    &  \quad +
   \left [  \mathbf{F}_1 ( \hat{\mathbf{x}}^{\textrm{raw}},\mathbf{b}_1 ) - \mathbf{F}_1 (\mathbf{x},\mathbf{b}_1) \right ]  \label{eq:delta1} \\
   & =  \boldsymbol{\delta}_0 + \boldsymbol{\delta}_1 \nonumber
  \end{align}

This representation decomposes the discrepancy into two terms, denoted $\boldsymbol{\delta}_0$ and $\boldsymbol{\delta}_1$. The $\boldsymbol{\delta}_0$ term is related to the spectral residual. Since $\mathbf{y} = \mathbf{F}_0 (\mathbf{x}, \mathbf{b}_0) + \boldsymbol{{\epsilon}}$,
  \begin{align}
    \boldsymbol{\delta}_0 & =  \mathbf{F}_0 (\mathbf{x},\mathbf{b}_0) - \mathbf{F}_1 ( \hat{\mathbf{x}}^{\textrm{raw}},\mathbf{b}_1 )  \nonumber \\
   & = \mathbf{y} - \boldsymbol{\epsilon} \nonumber - \hat{\mathbf{y}}
  \end{align}
The OCO-2/3 operational spectral residuals, $\mathbf{y} - \hat{\mathbf{y}}$, have approximately zero mean over large ensembles of soundings, particularly with the inclusion of empirical orthogonal functions (EOFs) in the retrieval \citep{ocoatbd_v10,taylor_v10}. In combination with the zero mean noise 
$\boldsymbol{\epsilon}$, we have   
$       E (\boldsymbol{\delta}_0) \approx \mathbf{0} $. Properly accounting for variability in this term can be challenging, and experience with OCO-2/3 spectral residuals revealed that it does not contribute substantially to realistic patterns of bias in simulated retrievals.

In the current work, the focus is drawn to $\boldsymbol{\delta}_1 = \mathbf{F}_1 ( \hat{\mathbf{x}}^{\textrm{raw}},\mathbf{b}_1 ) - \mathbf{F}_1 (\mathbf{x},\mathbf{b}_1)$, because this term can have a nonzero mean and can result in simulations with realistic patterns of retrieval bias if estimated appropriately.
The model discrepancy estimation is carried out by evaluating the forward model at the retrieved and ensemble states for $n_{\textrm{ref},i} \approx 500$ reference soundings in each geophysical template. As noted in Section~\ref{sec:templates}, these templates are SOM clusters over land, and Transcom regions over ocean. For each reference sounding $j$ in template $i$, a normalized discrepancy $\mathbf{z}_{\delta,i,j}$ is computed as 

\begin{equation}
    \mathbf{z}_{\delta,i,j} = \boldsymbol{\Sigma}^{-1/2}_{\epsilon,i,j} \left [ \mathbf{F}_1 ( \hat{\mathbf{x}}_{i,j}^{\textrm{raw}},\mathbf{b}_1 ) - \mathbf{F}_1 ( \mathbf{x}_{\textrm{ens},i,j},\mathbf{b}_1 )  \right ] 
     \label{eq:zdelta}
\end{equation}
The difference in forward model evaluations is normalized with the diagonal matrix 
\[ \boldsymbol{\Sigma}^{-1/2}_{\epsilon,i,j} \equiv \textrm{diag} ( 1 / \sigma_{\epsilon,i,j,1}, \ldots ,  1 / \sigma_{\epsilon,i,j,L}  ),  \]
where $\sigma_{\epsilon,i,j,\ell}$ is the spectral measurement noise standard deviation for spectral sample $\ell$ for each reference sounding. Here, the ensemble state $\mathbf{x}_{\textrm{ens}}$ is used to approximate the true state $\mathbf{x}$ as outlined in Table~\ref{table:stateens}. Importantly, $\mathbf{x}_{\textrm{ens}}$ includes the bias-corrected XCO$_2$, which will generally yield nonzero differences in forward-model evaluations in the weak CO$_2$ and strong CO$_2$ bands. In addition, $\mathbf{x}_{\textrm{ens}}$ includes the a priori surface pressure, translating to nonzero differences in the O$_2$ A-band.

The collection of normalized differences $\mathbf{z}_{\delta,i,j}$ within each template is used to estimate the mean $\boldsymbol{\mu}_{\delta,i,f(j)}$ and covariance $\boldsymbol{\Sigma}_{\delta,i,f(j)}$ of model discrepancy for the population. Separate estimates are made for each of the eight cross-track spatial footprints, where $f(j) \in \{1, \ldots, 8\}$ indexes the footprint number for each reference sounding. This approach parallels the use of separate EOF eigenvectors per footprint in the ACOS algorithm \citep{taylor_v10,ocoatbd_v10}, since each footprint corresponds to unique physical locations on the OCO-2/3 instruments. The mapping of wavelength $\lambda_{i,j,\ell}$ to spectral sample index $\ell$ varies across these footprints, as do flagged spectral channels, or bad samples. Thus, the properties of model discrepancy in the radiance space could also be different \citep{l1batbd}.

The estimate for the mean normalized discrepancy is the sample average of the individual normalized differences for template $i$, footprint $j^{\prime}$, and spectral channel $\ell$,
\[ \hat{\mu}_{\delta,i,j^{\prime},\ell} = \frac{1}{n_{i,j^{\prime}}} \sum_{f(j) = j^{\prime}} z_{\delta,i,j,\ell} \]

Some reference soundings yield extreme normalized discrepancies $\mathbf{z}_{\delta,i,j}$, for certain spectral samples or for most of individual bands. In order to mitigate these outliers in the estimation of the covariance $\boldsymbol{\Sigma}_{\delta,i,j^{\prime}}$, a robust estimation strategy is used. The estimate,
\begin{equation}
\hat{\boldsymbol{\Sigma}}_{\delta,i,j^{\prime}} = \hat{\mathbf{D}}_{\delta,i,j^{\prime}} \; \hat{\mathbf{R}}_{\delta,i,j^{\prime}} \;  \hat{\mathbf{D}}_{\delta,i,j^{\prime}}  
    \label{eq:sigmadelta}
\end{equation}
combines a diagonal matrix $\hat{\mathbf{D}}_{\delta,i,j^{\prime}}$ of standard deviations for each spectral channel, and a matrix $\hat{\mathbf{R}}_{\delta,i,j^{\prime}}$ of spectral channel correlations. This correlation matrix is estimated using the Spearman rank correlations of the normalized discrepancies $\mathbf{z}_{\delta,i,j^{\prime}}$, and robust estimates of the individual channel standard deviations are assembled using a scaled interquartile range (IQR),
\begin{align}
\hat{\boldsymbol{\Sigma}}_{\delta,i,j^{\prime}} & \equiv \textrm{diag} 
 ( \hat{\sigma}_{\delta,i,j^{\prime},1}, 
 \; \ldots ,  \;
 \hat{\sigma}_{\delta,i,j^{\prime},L}) \nonumber \\
 \hat{\sigma}_{\delta,i,j^{\prime},\ell} & = 
 \textrm{IQR} \; \left \{ z_{\delta,i,j,\ell}; \; f(j) = j^{\prime} \right \} / 1.349 \nonumber 
\end{align}
The scaling factor of 1.349 corresponds to the relationship between IQR and standard deviation for a Gaussian distribution. Finally, a PCA is performed on $\hat{\boldsymbol{\Sigma}}_{\delta}$ and approximately 50 leading components are retained to reduce the effective dimensionality of the model discrepancy.

\begin{figure}
    \centering
    \includegraphics[width=.96\textwidth]{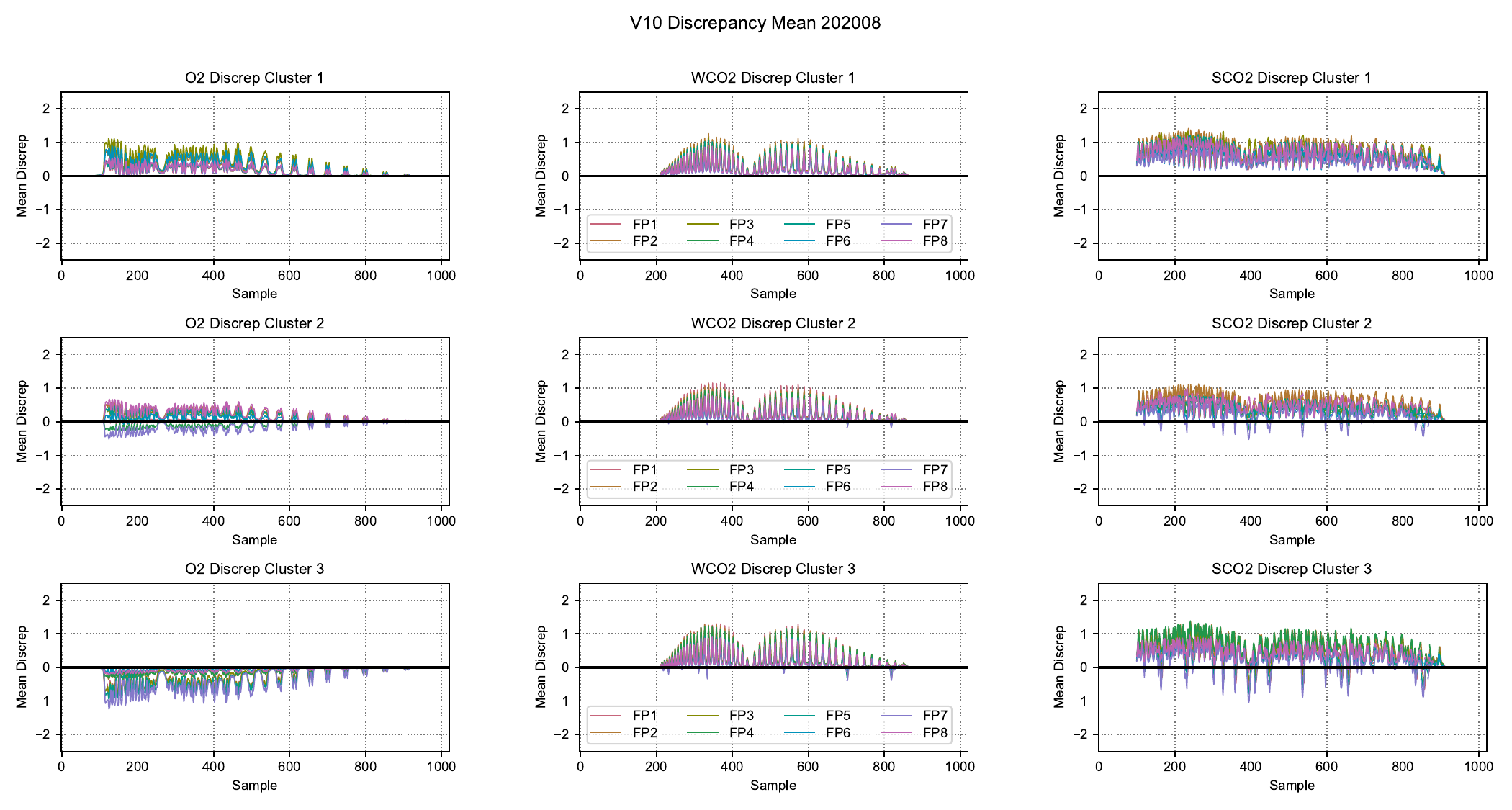} 
    \caption{Estimated mean model discrepancy $\hat{\boldsymbol{\mu}}_{\delta}$ for OCO-2 V10 for August 2020. Panel rows represent three SOM clusters, and panel columns show the three spectral bands.}
    \label{fig:discrep_v10}
\end{figure}

\begin{figure}
    \centering
    \includegraphics[width=.96\textwidth]{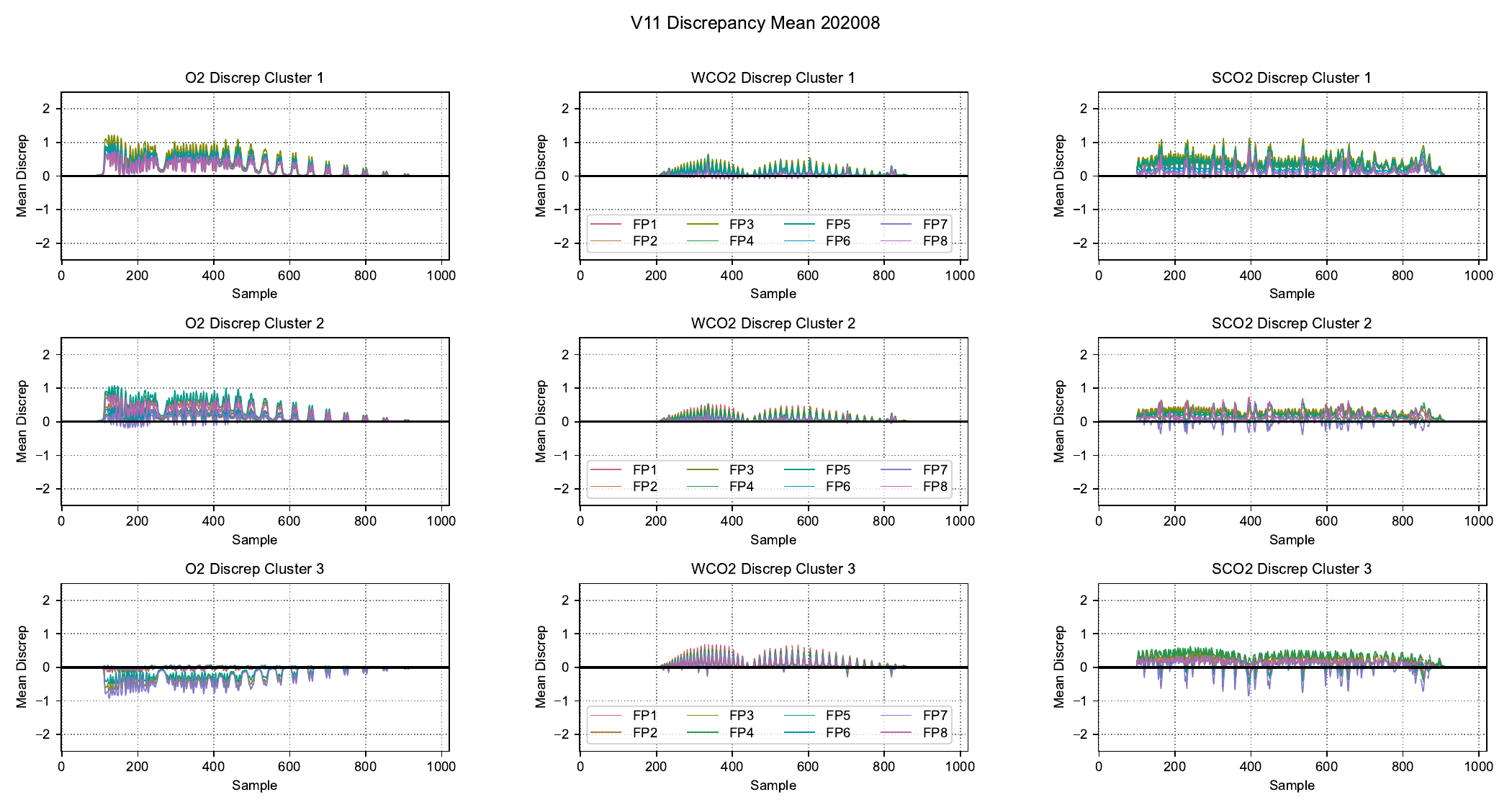} 
    \caption{Estimated mean model discrepancy $\hat{\boldsymbol{\mu}}_{\delta}$ for OCO-2 V11. Panel rows represent three SOM clusters, and panel columns show the three spectral bands.}
    \label{fig:discrep_v11}
\end{figure}

Figure~\ref{fig:discrep_v10} displays the mean model discrepancy estimate $\hat{\boldsymbol{\mu}}_{\delta}$ as a function of spectral channel $\ell$ across three SOM clusters $i=1,2,3$ and for each footprint $j^{\prime}$ for OCO-2 V10 land data in August 2020. Figure~\ref{fig:discrep_v11} shows the corresponding $\hat{\boldsymbol{\mu}}_{\delta}$ estimate for OCO-2 V11 data for the same collection of clusters and reference soundings. The V11 discrepancy estimates are generally smaller in magnitude across the weak CO$_2$ and strong CO$_2$ bands, a feature that is broadly consistent across months and templates. This reduction in the mean model discrepancy aligns with changes in the ACOS forward model $\mathbf{F}_1$ and parameters $\mathbf{b}_1$ across product and algorithm versions. In particular, updates to the absorption coefficient (ABSCO) forward-model parameters, including their scale factors across the specral bands, yielded reductions in global bias of the raw retrieved XCO$_2$ in V11 relative to V10.

\section{Retrieval Simulations}
\label{sec:simretrieve}

After statistical parameters have been estimated as outlined in Sections~\ref{sec:marginal} and \ref{sec:discrepancy}, the simulation of states and model discrepancy is performed. This procedure uses $n_{\textrm{ref},i} \approx 50$ reference soundings per template. The actual number of reference soundings is taken to be proportional to the number of OCO-2/3 soundings per template, $n_{\textrm{ref},i} \propto n_{\textrm{ens},i}$. For each reference sounding, $k = 1, \ldots, n_{\textrm{sim},i,j}$ random independent realizations of state vectors, model discrepancy, and measurement noise are generated, 
\begin{align}
   (\mathbf{x}_{\textrm{sim},i,j,k} - \mathbf{x}_{a,i,j}) & \sim \textrm{GMM} \left (Q_i, \{\hat{\boldsymbol{\mu}}_{\mathbf{x},i,q}, \hat{\boldsymbol{\Sigma}}_{\mathbf{x},i,q}, \hat{\pi}_{\mathbf{x},i,q} \}_{q=1}^{Q_i} \right ) 
   \nonumber \\
   \boldsymbol{\delta}_{\textrm{sim},i,j,k} &  \sim \boldsymbol{\Sigma}^{1/2}_{\epsilon,i,j} \; \mathcal{N} \left (  \hat{\boldsymbol{\mu}}_{\delta,i,f(j)} ,\hat{\boldsymbol{\Sigma}}_{\delta,i,f(j)} \right ) \nonumber \\
   \boldsymbol{\epsilon}_{\textrm{sim},i,j,k} & \sim \mathcal{N}  \left (  \mathbf{0} ,\boldsymbol{\Sigma}_{\epsilon,i,j} \right )   \nonumber
   \end{align}
The simulated discrepancy $\boldsymbol{\delta}_{\textrm{sim},i,j,k}$ results from scaling a multivariate Gaussian draw by the spectral noise standard deviations in $\boldsymbol{\Sigma}^{1/2}_{\epsilon,i,j} $, since the discrepancy parameters were estimated in normalized units (Section~\ref{sec:discrepancy}). The number of replicates $n_{\textrm{sim},i,j} = 100$ is constant across the experiments. The overall numbers of clusters, reference soundings, and statistical replicates were balanced to meet computational cost constraints for executing forward runs and retrievals.

The simulated states $\mathbf{x}_{\textrm{sim}}$ and model discrepancy $\boldsymbol{\delta}_{\textrm{sim}}$ are saved to {\it{scene files}} along with the corresponding reference sounding a priori states $\mathbf{x}_{a}$ and forward-model parameters $\mathbf{b}_1$. The scene files are processed by the L2FP software, which produces the simulated radiances $\mathbf{y}_{\textrm{sim}}$, executes the operational retrieval, and saves the corresponding retrievals $\hat{\mathbf{x}}_{\textrm{sim}}$.

\begin{figure}
    \centering
    \includegraphics[width=.7\textwidth]{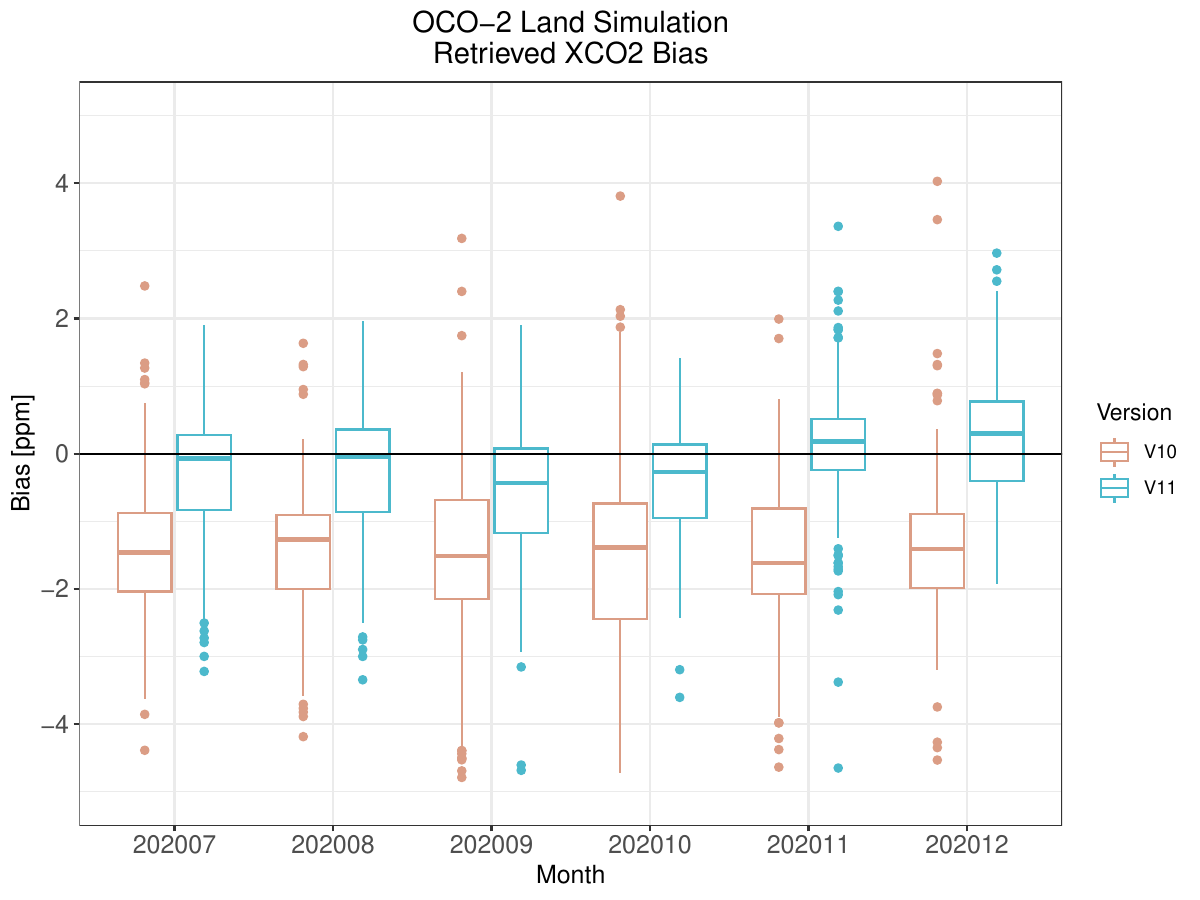} 
    \caption{Summary of average retrieval errors, $\widehat{\textrm{XCO}}^{\textrm{raw}}_{2,\textrm{sim}} - \textrm{XCO}_{2,\textrm{sim}}$ for OCO-2 land simulations across multiple months in 2020. Boxplot colors represent different retrieval algorithm versions.}
    \label{fig:simxco2bias_v10v11}
\end{figure}

Figure~\ref{fig:simxco2bias_v10v11} summarizes the distribution of raw XCO$_2$ retrieval error across the reference soundings and clusters for OCO-2 land simulations. Results for both V10 and V11 are shown. The changes in estimated model discrepancy between algorithm versions (Figures~\ref{fig:discrep_v10}-\ref{fig:discrep_v11}) translate to differences in overall bias in the simulated retrievals for the two versions of the algorithm. 

\subsection{Post Hoc Uncertainty Quantification}

With simulated retrievals $\hat{\mathbf{x}}_{\textrm{sim}}$ in hand, investigations of various joint and conditional distributions are feasible, as illustrated in the bottom portion of Figure~\ref{fig:sim_expt_schematic}. The post hoc UQ methodology developed by \citet{bravermanuq} gives particular focus to the conditional distribution 
 $[ \mathbf{x}_{\textrm{sim}} | \hat{\mathbf{x}}_{\textrm{sim}}]$ and the univariate conditional, $[\textrm{XCO}_{2,\textrm{sim}} | \hat{\mathbf{x}}_{\textrm{sim}}] $. This is achieved by fitting a GMM to the joint distribution of the simulated true XCO$_2$ and the retrieved state vector,
\begin{equation}
  (\textrm{XCO}_{2,\textrm{sim}}, \hat{\mathbf{x}}_{\textrm{sim}} ) \sim \textrm{GMM} \left (P, \{\boldsymbol{\mu}_{\mathbf{x},\hat{\mathbf{x}},p}, \boldsymbol{\Sigma}_{\mathbf{x},\hat{\mathbf{x}},p}, \pi_{\mathbf{x},\hat{\mathbf{x}},p} \}_{p=1}^{P} \right ) \label{eq:postgmm} 
\end{equation}
One global GMM is fit to all simulated land retrievals for each month and mission, and a separate GMM is fit to the simulated ocean retrievals. Some state vector elements are dropped from $\hat{\mathbf{x}}_{\textrm{sim}}$ in this GMM fit. These components include cloud ice, cloud water, and spectral dispersion (Table~\ref{table:stateens}). The remaining state vector elements are scaled and standardized, and a PCA is performed to reduce dimensionality before fitting the GMM. The post hoc UQ also incorporates a bias correction, as systematic differences between true and retrieved XCO$_2$ are incorporated into the conditional means and covariances in the GMM.

The GMM parameters for each month are saved and can be combined with the mission's operational Level 2 Diagnostic products \citep[Table~\ref{table:ocoproducts};][]{oco2_l2dia_v11,oco2_l2dia_v11_2,oco3_l2dia_v11} to construct conditional distributions for XCO$_2$ for individual OCO-2/3 observations. The post hoc UQ models for land are estimated from simulations of nadir and glint observations, but the model can be applied to other observing modes. \citet{bravermanuq} demonstrated the application to OCO-2 target observations, and the approach can be applied to OCO-3 Snapshot Area Map (SAM) observations.

\begin{figure}[ht]
    \centering
    \includegraphics[width=.7\textwidth]{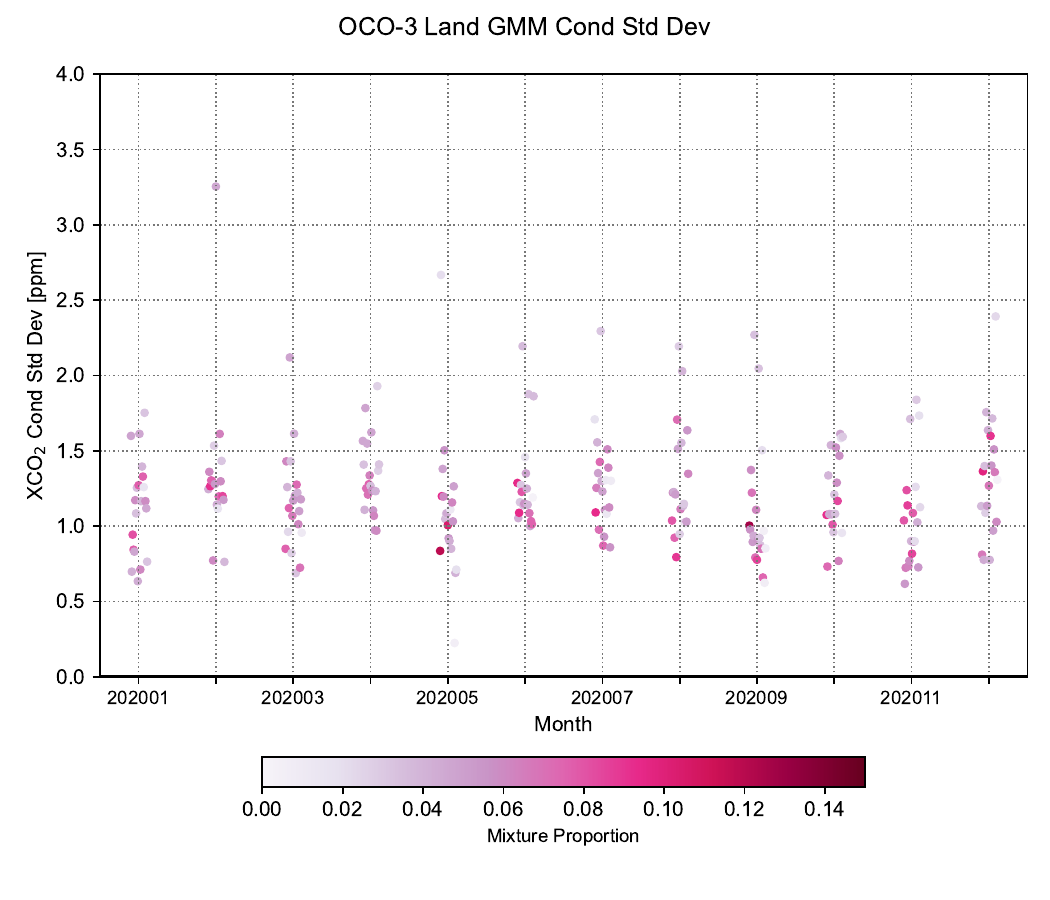} 
    \caption{Conditional standard deviation, $s_{\textrm{XCO2}|\hat{\mathbf{x}},p}$ for each mixture component in post hoc UQ models fit to OCO-3 land simulations. Colors represent each component's population mixing weight $\pi_{\mathbf{x},\hat{\mathbf{x}},p}$.}
    \label{fig:oco3_gmm_2020}
\end{figure}

The GMM parameters in (\ref{eq:postgmm}) provide the necessary information to describe the post-retrieval XCO$_2$ uncertainty through the univariate conditional, $[\textrm{XCO}_{2,\textrm{sim}} | \hat{\mathbf{x}}_{\textrm{sim}}] $. In general, this distribution is a mixture with weights as outlined in \citet{bravermanuq}. For many, but not all, soundings, the sounding-specific distribution has weight concentrated on one of the mixture components in  (\ref{eq:postgmm}), with a component-specific conditional standard deviation, $s_{\textrm{XCO2}|\hat{\mathbf{x}},p}$.  Figure~\ref{fig:oco3_gmm_2020} shows these single-component standard deviations across 12 months of OCO-3 land simulations. Each component of the GMM is shown, with the symbol color representing the component's population mixing weight $\pi_{\mathbf{x},\hat{\mathbf{x}},p} $.

\section{Discussion} \label{sec:conclusions} 

The procedures for the OCO-2/3 SBUQ implementation outlined in this document combine the framework developed by \citet{bravermanuq} with practical insights from the most recent versions of the ACOS algorithm and OCO-2/3 data product pipeline. Construction of geophysical templates and state ensemble distributions, as well as estimation of model discrepancy, are key steps in producing simulations with realistically representative patterns of retrieval bias and variability. Further refinement of these steps of the SBUQ pipeline will be subjects for future research for the OCO-2/3 and other remote sensing observing systems.

The SBUQ implementation for OCO-2/3 presented here makes use of the full {\it{retrospective}} data records for the missions (Table \ref{table:ocoproducts}), and the corresponding computing and data analysis have been performed offline from the missions' operational data processing. Some modifications would be required to produce SBUQ results operationally and to incorporate the results into the routine mission product pipeline. The missions produce a smaller population of L2FP retrievals at low latency in a {\it{forward stream}} with preliminary calibration information \citep{taylor_v11}. These forward stream results could be used to inform the estimation of state ensembles and model discrepancy, enabling simulations to be produced at a faster cadence.

The SBUQ experiments described here were designed to enable post hoc UQ through the conditional distribution $[\mathbf{x}|\hat{\mathbf{x}}]$ for global observations from OCO-2/3. At the same time, the simulation experiments contain substantial information about the observing systems that can be used for other purposes. They also provide samples from the conditional distribution $[\mathbf{x}|\mathbf{y}]$, which can serve as training data for direct retrieval methods, with the potential for incorporating robust UQ. Modifications to the experimental design might be needed for these approaches to achieve optimal performance.


\clearpage

\section*{Acknowledgements}
The work described in this report
was performed at the Jet Propulsion Laboratory, California Institute of
Technology, under contract with NASA. The authors thank Jenn\'{y} Brynjarsd\'{o}ttir, Noel Cressie,  Michael Gunson, Emily Kang, and Bledar Konomi for helpful discussions. Input from the OCO-2/3 ABSCO, algorithm, calibration, and validation teams is also appreciated.

\bibliographystyle{ametsocV6}
\bibliography{oco2ref}

\end{document}